\documentclass[runningheads]{llncs}
\usepackage[T1]{fontenc}
\usepackage{newtxtext}
\usepackage[varvw]{newtxmath}
\usepackage{graphicx}
\usepackage{bbding}
\usepackage{booktabs}
\usepackage{array}
\usepackage{microtype}
\usepackage{xurl}
\usepackage[hidelinks]{hyperref}

\begin{document}

\title{When Should a Delegated Wallet Send Its Second Payment? Measuring EIP-7702 In-Flight Limits Across Ethereum Clients}
\titlerunning{Second Payments from EIP-7702 Delegated Wallets}

\author{Suhua Wang\inst{1} \and
Ruixin Yu\inst{2} \and
Zifan Wang\inst{2} \and
Xiaoxin Sun\inst{2}\texorpdfstring{\textsuperscript{(\Envelope)}}{}}
\authorrunning{S. Wang et al.}
\institute{Department of Computer Science, Changchun Humanities and Sciences College,\\ Changchun, China\\
\email{wangsuhua@ccrw.edu.cn} \and
School of Information Science and Technology, Northeast Normal University,\\ Changchun, China\\
\email{\{yuruixin114,wangzifan217,sunxx772\}@nenu.edu.cn}}

\maketitle

\begin{abstract}
EIP-7702 lets an externally owned account (EOA) delegate its code to a smart contract and recommends at most one pending transaction per delegated account, leaving a wallet's second-payment delay and response unclear. To fill this gap, we combine source analysis, 488 controlled runs across all five major Ethereum execution clients, and passive mainnet data. On Geth's default path, the pool rejects a delegated sender's second payment yet the remote procedure call (RPC) returns its hash; waiting for the local tracker's one-minute recheck yields median delays of 8.5\,s to 53\,s by phase (${\sim}1$\,s for ordinary senders), persisting across HTTP, peer-to-peer relay and load-balanced RPC nodes. Holding the second payment until the first receipt saves delegated wallets 16.1\,s on average at 12\,s blocks while costing ordinary wallets 11.7\,s; both effects vanish once intents are one block apart. Among current releases, only Geth's default path defers silently: Reth, Nethermind, Erigon, Besu 26.11.2 and Geth without local tracking return explicit errors (succeeding in ${\sim}3$\,s on post-receipt retry), whereas Besu 25.10.0 accepted all 96/96 (88 same-block pairs). Mainnet has delegated same-block pairs, yet public mempool feeds jointly saw none. Wallets should gate by account state (including pending authorizations) and ingress; passive traces cannot estimate prevalence.

\end{abstract}

\section{Introduction}

EIP-7702, activated on Ethereum and several EVM chains in 2025, lets an externally owned account (EOA) point its code to a smart contract while keeping its address and private key~\cite{eip7702}. Wallets use it to add batching, sponsorship and recovery to existing accounts, and millions of accounts have been upgraded within months~\cite{huang2026eip7702}. Delegation also weakens an assumption that transaction pools rely on: once an account carries code, transactions sent by \emph{other} accounts can execute that code and drain its balance, so a pool can no longer predict whether the account's queued transactions will remain valid. The EIP therefore recommends that clients accept at most one pending transaction from an EOA with a non-zero delegation~\cite{eip7702}.

This in-flight limit collides with a common wallet pattern: two independent payments issued in quick succession, such as an approval followed by a swap or two transfers to different merchants. A wallet submits each payment with \texttt{eth\_sendRawTransaction}, which returns a transaction hash, and then polls for a receipt~\cite{execapis,viemReceipt}. In February 2026, MetaMask users reported swaps failing on Base and Polygon with the error ``in-flight transaction limit reached for delegated accounts''; the fix merged a month later bundles approval and swap into one atomic batch~\cite{metamaskPR,metamaskIssue}. Batching changes the product semantics, however: two payments share one receipt and fail together. Whenever a wallet keeps two independently confirmable payments, it must decide \emph{when} to send the second one.

Existing measurements do not answer this question. Transaction-latency studies measure the time from first mempool sighting to inclusion across all transactions~\cite{liu2022eip1559,pacheco2023}, and EIP-7702 studies focus on security risks~\cite{huang2026eip7702}. Nobody has measured how long a delegated wallet's second payment actually waits, where that time goes, whether holding it until the first receipt helps or hurts, or whether clients behave alike.

We take the second payment intent as the unit of analysis and measure from the moment the user issues it until the wallet first observes its successful receipt, including any time the wallet itself holds the payment. We audit the submission code of the five major execution clients (Geth, Reth, Nethermind, Erigon and Besu) plus L2 and node-packaging defaults, run 488 controlled runs across all five clients and multi-node topologies with hash-identical signed payments, and examine one hour of public mempool data, one full day of the canonical chain, and one day of a private-ingress archive. Our results reveal three client behaviors under the same EIP recommendation:
\textbf{silent deferral}, where the RPC returns a hash although the pool rejected the transaction;
\textbf{explicit rejection}, where the RPC returns an error; and
\textbf{no delegated-specific limit}.
Among current releases, only Geth's default path defers silently, and the third behavior survives only in Besu before November 2026. Our contributions are:
\begin{itemize}
\item We locate the wait. On Geth v1.17.10 the second payment is deferred to the local tracker's periodic recheck, so its delay ranges from about 8.5\,s to 53\,s depending on recheck phase. Given observed chain heads, a mechanism model predicts the inclusion block of all 483 affected payments across 21 recheck events (Sect.~\ref{sec:rq1}).
\item We quantify receipt gating across 2/6/12\,s block intervals and 0.25--24\,s intent gaps. At 12\,s intervals gating saves delegated wallets 16.1\,s on average and costs ordinary wallets 11.7\,s; both effects vanish once the gap reaches one block (Sect.~\ref{sec:rq2}).
\item We measure all five major clients and multiple topologies: Reth (v1.8.2, v2.11.0), Nethermind 2.2.2, Erigon v3.8.2, Besu 26.11.2 (96/96 each) and Geth \texttt{nolocals} (83/83 in-flight) reject explicitly, and retrying after the first receipt succeeds in ${\sim}3$\,s; Besu 25.10.0 accepted 96/96 (88 same-block); and Geth's default path defers silently across IPC, HTTP, P2P relay and load-balanced nodes (Sect.~\ref{sec:rq3}).
\item We delimit passive data: delegated same-block pairs exist on mainnet and in a private-ingress archive, yet the public mempool feed jointly saw none (Sect.~\ref{sec:rq4}).
\end{itemize}

\section{Background}

\subsection{EIP-7702 and the In-Flight Limit}
A Type-4 (set-code) transaction carries signed authorizations that write a \emph{delegation indicator}, the prefix \texttt{0xef0100} followed by a contract address, into an EOA's code. Afterwards the EOA keeps sending ordinary Type-2 transactions, but any call into the account runs the delegate's code. (Sponsored flows routed as ERC-4337 user operations~\cite{erc4337} use a bundler EOA as the outer sender and are governed by bundler rules instead; we study self-funded Type-2 payments signed by the delegated EOA itself.) Because calls from other senders can alter a delegated EOA's balance or nonce without its signature, the EIP recommends that clients accept at most one pending transaction from an EOA with a non-zero delegation~\cite{eip7702}, without specifying what the submission RPC should return when the limit is hit.

\subsection{The Submission Path in Geth}
\begin{figure}[t]
\centering
\includegraphics{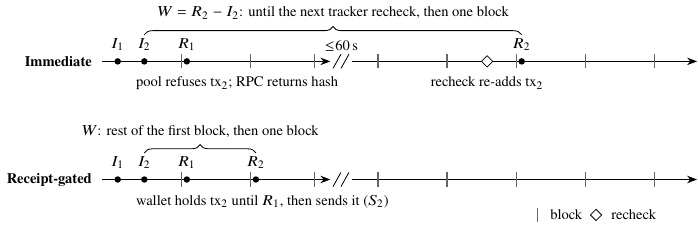}
\Description{Two horizontal timelines. In the immediate policy the second transaction is rejected by the pool but its hash is returned; it is re-added at the next tracker recheck, up to about a minute later, and included in the following block. In the receipt-gated policy the wallet holds the second transaction until the first receipt, then sends it and it is included one block later.}
\caption{Second payment of a delegated sender on Geth's default local path (schematic, not to scale). $I$: payment intent, $S_2$: submission of the second payment, $R$: first observed successful receipt.}
\label{fig:timeline}
\end{figure}

In Geth, \texttt{eth\_sendRawTransaction}---over IPC, HTTP or WebSocket alike---hands a decoded transaction to the backend, which tries to add it to the legacy pool~\cite{gethSource}. If the sender has code or a pending authorization and already has an executable pending transaction, a transaction with a different nonce is rejected with an in-flight limit error. By default, Geth tracks locally submitted RPC transactions: the in-flight error and a delegated nonce gap are classified as \emph{temporary}, so the transaction is handed to the local tracker and the RPC returns its hash~\cite{gethSource}. The tracker checks its transactions about 10\,s after its loop starts and then again one minute after each check completes, re-adding tracked transactions that are missing from the pool; both intervals are hard-coded in v1.17.10 and remain unchanged on master as of 27 November 2026~\cite{gethSource}, and mainstream L1 node packages (Eth Docker, DAppNode) keep this default~\cite{l1Packaging}. Passing \texttt{-{}-txpool.nolocals} disables the tracker and surfaces the pool error, as do L2 setups that forward to a sequencer or run Reth (e.g., \texttt{op-geth} sequencer forwarding and Base's \texttt{base-reth-node})~\cite{opGethBase}. Figure~\ref{fig:timeline} contrasts our two main policies on Geth's default path.

\section{Methodology}

\subsection{Research Questions}
\textbf{RQ1:} After a delegated sender's second payment returns a hash, where does its wait go, and what sets it?
\textbf{RQ2:} Across block intervals and intent gaps, what does receipt gating gain or cost?
\textbf{RQ3:} Do other clients and ingress paths behave alike?
\textbf{RQ4:} What can passive mainnet data confirm, and what can it not?

\subsection{Policies and Metrics}
For one wallet, let $I_1$ and $I_2$ be the scheduled times of the first and second payment intents ($I_2 - I_1 = g$, the \emph{intent gap}), $S_2$ the time the wallet submits the second payment, and $R_1$, $R_2$ the times at which the wallet first observes the corresponding successful receipts. The \emph{immediate} policy submits at $S_2 = I_2$; the \emph{receipt-gated} policy submits at $S_2 = \max(I_2, R_1)$; on explicit-error paths we also evaluate \emph{retry-on-error}, which submits at $I_2$ and, only upon an RPC error, resubmits the same signed bytes once at $R_1$. Our primary metric is the user-visible wait
\begin{equation}\label{eq:wait}
W = R_2 - I_2 = \underbrace{(S_2 - I_2)}_{\text{held in wallet}} + \underbrace{(R_2 - S_2)\rlap{\,.}}_{\text{RPC, pool, block, observation}}
\end{equation}
Every payment is evaluated by~\eqref{eq:wait} and submitted at most once (at most twice under retry-on-error); RPC errors, reverts and payments without a receipt by observation end remain in the denominator with $W=\infty$. We call a second payment \emph{affected} if $W > g + 2P$ for block interval $P$---a conservative deferral indicator that no gated payment exceeded in E4 (the tighter bound $W > 2P + 0.5$\,s, since an unthrottled or gated payment waits at most $\max(P, 2P - g)$ plus polling, gives the same $g \ge P$ boundary with 0/96 affected). Receipts denote local execution observation, not finality.

\subsection{Testbed and Workload}
We run Geth v1.17.10 (commit \texttt{1df30b18}, Go 1.27.3) in developer mode~\cite{gethDev} with a fixed block interval $P$, local IPC, no peers and \texttt{GOMAXPROCS=4} on a Linux 6.8 x86-64 server, starting a fresh chain for every run (and likewise Reth v1.8.2 in E7). To measure all five clients and multi-node topologies on a common post-merge chain (E9, E11), we also drive Geth v1.17.10, Reth v2.11.0, Nethermind 2.2.2, Erigon v3.8.2, Besu 26.11.2 and Besu 25.10.0 over persistent local HTTP from a shared Prague genesis using a 2\,s Engine API V4 slot clock (starting payload construction at each slot boundary and sealing 2\,s later, pinned to four logical CPUs). An observer polls the chain head about every 100\,ms and fetches block receipts. Each run replays 128 pre-signed Type-2 payments: 32 wallets each issue two payment intents separated by $g$ (default 0.25\,s), interleaved with 64 independent probe payments from separate ordinary wallets, at 8 payments/s over 16\,s. Observation continues until all receipts are seen or 180\,s after the 22\,s primary window. In \emph{delegated} runs the 32 wallets carry a verified delegation indicator installed before measurement; in \emph{ordinary} runs they have empty code. For a given seed, all policies, clients and topologies replay byte-identical signed payments in the same order, so differences are paired; seeds change keys only. Source audits verify pool admission, \texttt{eth\_sendRawTransaction} error mapping and default flags at pinned commits across all measured clients plus \texttt{op-geth}, Bor, Base, Eth Docker and DAppNode.

\subsection{Experiment Matrix}
Table~\ref{tab:matrix} lists the controlled and offline experiments. E1 replicates an earlier campaign at the original fixed start phase with all four cells interleaved. E2 shifts the start of sending by 0--50\,s relative to node start. E3 and E4 draw each seed's start offset from a hash fixed before the runs to sample recheck phase. E5 and E7--E11 vary client implementation, version, retry policy, atomic batching and HTTP/multi-node ingress topology.

\begin{table}[t]
\centering
\caption{Experiment matrix. Cells: \{ordinary, delegated\} $\times$ \{immediate, receipt-gated\}; $P$: block interval; $g$: intent gap. All 488 controlled runs completed measurement.}
\label{tab:matrix}
\setlength{\tabcolsep}{4pt}
\begin{tabular}{@{}ll>{\raggedright\arraybackslash}p{9.2cm}r@{}}
\toprule
ID & RQ & Design & Runs \\
\midrule
E1 & 1 & Geth dev, 4 cells $\times$ 8 seeds, $P{=}2$\,s, $g{=}0.25$\,s, fixed phase, interleaved & 32\\
E2 & 1 & Geth dev, 3 cells $\times$ 6 start offsets (0--50\,s) $\times$ 3 seeds, verbose logs & 54\\
E3 & 2 & Geth dev, 4 cells $\times$ $P\in\{2,6,12\}$\,s $\times$ 5 seeds, random phase & 60\\
E4 & 2 & Geth dev, 4 cells $\times$ $P\in\{2,12\}$\,s $\times$ $g\in\{0.25,\dots,24\}$\,s (8 gaps), 3 seeds & 192\\
E5 & 3 & Geth dev with/without \texttt{-{}-txpool.nolocals}, 4 cells $\times$ 3 seeds & 24\\
E7 & 3 & Reth v1.8.2 dev, 4 cells $\times$ 3 seeds, $P{=}2$\,s & 12\\
E8 & 3 & Geth dev, delegated atomic self-call batching both payments, 3 seeds & 3\\
E9 & 3 & Engine API ($P{=}2$\,s): 5 clients (6 releases), 4 cells $\times$ 3 seeds & 72\\
E10 & 3 & Retry-on-error vs.\ gated (Geth \texttt{nolocals}, Reth), 2 policies $\times$ 3 seeds & 12\\
E11 & 3 & Geth HTTP (Engine API): single, P2P relay, 2-RPC LB, 3 cells $\times$ 3 seeds & 27\\
E6 & 4 & Offline analysis of a full-day canonical-chain archive (no runs) & --\\
\bottomrule
\end{tabular}
\end{table}

\subsection{Mainnet Data}
\textbf{One hour.} From the canonical chain of 22 November 2026, 12:00--13:00 UTC, we take consecutive-nonce Type-2 pairs from the same sender with both transactions included in the hour, sample up to 2,000 senders by a fixed hash, and label each sender by its code at block 26,470,440, just before an 85-minute observation buffer; delegated labels are confirmed by two archival RPC endpoints, and senders that signed any authorization in the buffer are excluded. We join the pairs with 4.5 million public mempool observations from 21 reporter labels of the Xatu dataset~\cite{xatu}. \textbf{One day.} We repeat the pair construction over the full-day canonical archive (1,646,141 transactions). \textbf{Private ingress.} We match the published Flashbots Protect archive of 26 May 2026 (latest complete day in the public S3 archive)~\cite{flashbotsData} against the canonical chain and label senders at each pair's parent block.

\subsection{Validity Controls}
Designs, metrics and thresholds were pre-specified; post-hoc analyses are flagged. Conditions were interleaved in random order, and offline audits verify expected hashes, attempt bounds, and post-$R_1$ release for gated or retried payments. With the seed as the statistical unit (32 second payments per seed), we report across-seed medians of paired differences with a bootstrap 95\% CI for $n{=}8$ (E1) and exact $[\min,\max]$ spans for $n\in\{3,5\}$.

\section{Results}

\subsection{RQ1: Where Does the Second Payment Wait?}\label{sec:rq1}

Table~\ref{tab:effects}(a) shows the four cells at the original setting. An ordinary sender's second payment is observed 1.04\,s after its intent, whereas a delegated sender's takes 43.15\,s; holding it until the first receipt lowers this to 2.78\,s, a paired saving of 40.36\,s (95\% CI 39.88--40.37). For ordinary senders the same policy costs 1.75\,s (1.65--1.76). Independent probe payments have the same P95 of about 1.91\,s in all cells, so the delay is confined to the delegated sender. The interleaved replication matches an earlier, non-interleaved campaign (43.17, 2.79, 1.04, 2.79\,s) within 0.02\,s, which rules out a time-of-day confound.

\begin{table}[t]
\centering
\caption{Second-payment wait $W$ (s). (a) Fixed start phase, $P{=}2$\,s, 8 seeds: median of per-seed statistics [bootstrap 95\% CI]. (b) Random start phase, 5 seeds: median of within-seed paired differences of mean $W$, with $[\min,\max]$ across seeds.}
\label{tab:effects}
\setlength{\tabcolsep}{5pt}
\begin{tabular}{@{}llrrr@{}}
\multicolumn{5}{@{}l}{(a) E1}\\
\toprule
Sender & Policy & P50 [95\% CI] & P95 & Probe P95\\
\midrule
Ordinary & Immediate & 1.04 [1.03, 1.13] & 1.81 & 1.91\\
Ordinary & Receipt-gated & 2.78 [2.78, 2.80] & 3.77 & 1.91\\
Delegated & Immediate & 43.15 [42.66, 43.16] & 51.40 & 1.91\\
Delegated & Receipt-gated & 2.78 [2.78, 2.79] & 3.77 & 1.91\\
\bottomrule
\end{tabular}

\medskip
\begin{tabular}{@{}lrr@{}}
\multicolumn{3}{@{}l}{(b) E3}\\
\toprule
Block interval & Delegated: saving by gating & Ordinary: cost of gating\\
\midrule
2\,s & 21.81 [7.78, 29.83] & 1.50 [1.50, 1.51]\\
6\,s & 18.58 [16.36, 45.57] & 5.64 [5.64, 6.02]\\
12\,s & 16.06 [14.20, 43.55] & 11.68 [11.65, 12.04]\\
\bottomrule
\end{tabular}
\end{table}

\begin{figure}[t]
\centering
\includegraphics[width=\textwidth]{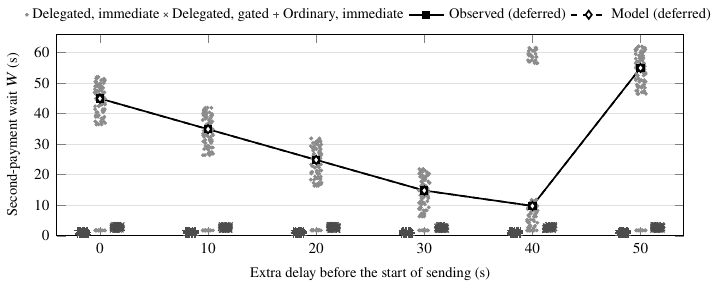}
\Description{Scatter plot of second-payment waits against the start offset. Immediate delegated payments form a sawtooth: medians fall from about 43 s at offset 0 to about 8.5 s at offset 40 and jump to about 53 s at offset 50. Gated delegated and immediate ordinary payments stay below 4 s. On the 483 deferred payments, the model median coincides with the observed median within 0.04 s.}
\caption{Phase sweep (E2, $P{=}2$\,s, 3 seeds per offset). Points show individual second payments; lines show per-seed medians on the same 483 deferred payments (unconditional medians across all 32 intents per run are ${\sim}1.7$\,s lower).}
\label{fig:phase}
\end{figure}

Verbose node logs explain the 43\,s. In two diagnostic runs, 27 and 29 late second payments were first refused with the in-flight limit error, yet each RPC call returned the expected hash, and every one of them entered the pool within 1\,s after the next non-empty tracker recheck. Figure~\ref{fig:phase} confirms that the recheck clock, not the workload, sets the wait: shifting the start by 10\,s shortens the median by about 10\,s (43.2, 33.1, 23.1, 13.1, 8.5\,s for offsets 0--40\,s), until sending starts just after a recheck (offset 50\,s) and jumps to 53.2\,s; gated delegated and immediate ordinary waits stay flat.

We model a deferred payment's inclusion as the first block after the first tracker recheck that follows the inclusion of the first payment. Given the observed head of the first payment and the logged recheck times, this predicts the inclusion block of all 483 deferred payments in E2, and every receipt arrives within one 100\,ms polling interval of the predicted head. The 483 payments share 21 recheck events in 18 runs, so they validate 21 events rather than 483 independent ones. Predicting from the start phase alone is less robust: such a prediction passed 34 of 36 validation checks against E3. In the two failures, at 2\,s intervals, the model placed eight first payments one block too late, which flipped the run median between about 7\,s and 54\,s; with the observed heads substituted, all 32 inclusion blocks of each run are predicted correctly.

\par\smallskip\noindent\textbf{Finding 1.}~\emph{On Geth's default path the second payment is accepted by the RPC but deferred by the pool, and the local tracker's one-minute recheck determines when it lands. Its wait therefore ranges from about one block to one recheck period plus one block, while other users' payments are unaffected.}\par\smallskip

\subsection{RQ2: When Should a Wallet Hold the Second Payment?}\label{sec:rq2}

With random start phases (E3, Table~\ref{tab:effects}(b); evaluated on per-seed means because bimodal deferral makes medians flip near recheck boundaries), gating saves delegated wallets 21.8, 18.6 and 16.1\,s on average at 2, 6 and 12\,s block intervals, and the saving is positive in all 15 seed pairs. The cost for ordinary wallets grows with the interval (1.5, 5.6, 11.7\,s) because a gated payment cannot share a block with the first one: in the original fixed-phase campaign, 218 of 256 immediate ordinary pairs were included in the same block, against none under gating. The saving shrinks with longer intervals because gated payments also wait longer, while the recheck period stays at one minute. At 12\,s intervals the saving still exceeds the cost, so the right policy depends on the account state. The wide seed spans of the saving reflect the recheck phase, which differs across seeds.

\begin{figure}[t]
\centering
\includegraphics[width=\textwidth]{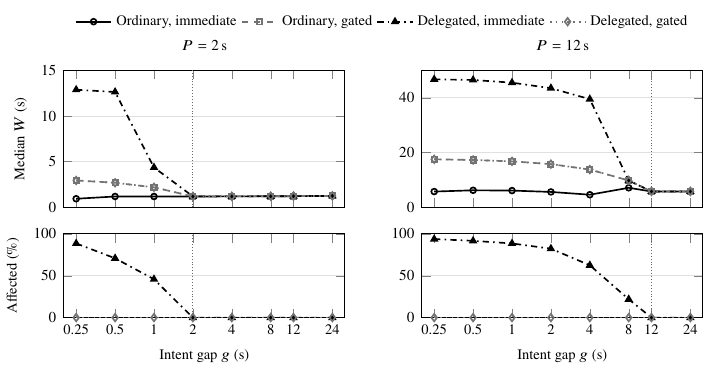}
\Description{Four panels. Top: median second-payment wait against intent gap for block intervals of 2 s and 12 s. Delegated immediate payments wait far longer than all other conditions for short gaps; all four conditions coincide once the gap reaches the block interval. Bottom: share of delegated second payments with a wait above the gap plus two block intervals; for immediate submission it falls from about 90 percent to zero at a gap equal to the block interval, and it is zero under gating.}
\caption{Intent-gap sweep (E4, 3 seeds per point). Top: median of per-seed median $W$. Bottom: share of delegated second payments with $W > g + 2P$ (96 per point). The dotted line marks $g = P$.}
\label{fig:gap}
\end{figure}

Figure~\ref{fig:gap} shows when the decision matters. All four conditions coincide once the intent gap reaches one block interval ($g \ge 2$\,s at $P{=}2$\,s, $g \ge 12$\,s at $P{=}12$\,s): by then the first payment is usually included, the in-flight limit no longer applies, and gating releases the second payment at once. Medians alone are misleading close to this boundary. At $P{=}12$\,s and $g{=}8$\,s, the median wait of immediate delegated payments equals that of gated ones (9.77\,s), but 21 of 96 payments (22\%) waited more than 32\,s; their mean wait was 18.7\,s against 10.1\,s, and their P95 was 39.0\,s against 15.1\,s. At $P{=}2$\,s and $g{=}1$\,s, 44 of 96 immediate delegated payments were affected. No gated payment was affected anywhere, and no immediate payment was affected once $g \ge P$ (0/96 per point; one-sided 95\% upper bound ${\sim}3.1\%$).

\par\smallskip\noindent\textbf{Finding 2.}~\emph{A delegated wallet should hold its second payment until the first receipt whenever the first payment is still pending, which matters for intent gaps shorter than one block interval; an ordinary wallet should not hold, because doing so forfeits same-block inclusion and costs roughly one block interval.}\par\smallskip

\subsection{RQ3: Do Other Clients and Ingress Paths Behave Alike?}\label{sec:rq3}

Table~\ref{tab:clients} summarizes measurements across all five clients and ingress topologies. Every client's current default rejects an in-flight delegated second payment explicitly except Geth's default path. On Reth (v1.8.2 dev IPC and v2.11.0 Engine API), the pool keeps one executable slot per delegated account and returns the pool error~\cite{rethSource}; all 96/96 immediate second payments failed explicitly. Under the shared 2\,s Engine API harness (E9), Nethermind 2.2.2 rejected 96/96 with \texttt{delegation nonce gap}~\cite{nethermindFilter}, and Erigon v3.8.2---which limits any sender with non-empty code---rejected 96/96 with \texttt{INTERNAL\_ERROR: in-flight transaction limit reached for delegated account}~\cite{erigonPool}. Besu flipped between releases on the identical workload: Besu 25.10.0 had only a generic nonce-distance threshold of 200~\cite{besuValidator}, accepting 96/96 in 1.54\,s (matching ordinary senders' 1.55\,s) and packing 88/96 pairs into the same block; Besu 26.11.2 (limit added in 26.11.0) rejected 96/96 with a generic \texttt{Transaction nonce is too distant from current sender nonce} error that omits delegation~\cite{besuLimits}. Disabling Geth's tracker (\texttt{-{}-txpool.nolocals}, E5) likewise rejected all 83/83 second payments sent while the first was still in flight (13/96 arrived after the first had landed and succeeded). Conversely, with Geth's default configuration over Engine API HTTP (E9, E11), silent deferral persisted identically across single-node HTTP, a separate RPC relay node forwarding over P2P to a builder, and two round-robin load-balanced RPC nodes (96/96 hashes returned per topology; tracker rechecks every 60.001\,s; P50 26.05--26.06\,s vs.\ 7.04--7.06\,s gated, saving 19.0\,s; baseline waits are higher on Geth and Nethermind under E9 because their payload builders snapshot at slot start). Receipt gating succeeded 96/96 everywhere, costing ordinary senders 2.49\,s in paired medians on Reth v1.8.2 dev (1.28 vs.\ 3.53\,s group medians from 1\,s dev-block commit lag), 1.70--2.01\,s on Besu, Reth v2.11.0 and Erigon, and 3.75--4.00\,s on Geth and Nethermind.

\begin{table}[t]
\centering
\caption{Scheduled delegated second payments ($P{=}2$\,s, $g{=}0.25$\,s, 3 seeds, 96 per cell; per-seed median spans). Every row is empirically measured.}
\label{tab:clients}
\footnotesize
\setlength{\tabcolsep}{1.8pt}
\begin{tabular}{@{}llll@{}}
\toprule
Client / topology & In-flight RPC & Immediate ($W$ P50) & Gated ($W$ P50)\\
\midrule
\multicolumn{4}{@{}l}{\emph{Dev-chain IPC \& local-tracker toggle (E5, E7)}}\\
Geth v1.17.10, default & hash (96/96) & 96/96, 42.6--43.9\,s & 96/96, 2.78--2.83\,s\\
Geth, \texttt{-{}-txpool.nolocals} & error (83/83)$^{a}$ & 13/96 pre-included$^{a}$ & 96/96, 2.78\,s\\
Reth v1.8.2 & error (96/96) & 0/96 succeed & 96/96, 3.03--3.78\,s\\
\midrule
\multicolumn{4}{@{}l}{\emph{Shared Prague Engine API harness over HTTP (E9, E11)}}\\
Geth v1.17.10 (HTTP) & hash (96/96) & 96/96, 26.05--26.07\,s & 96/96, 6.82--7.05\,s\\
Geth, relay / 2-RPC LB & hash (192/192) & 192/192, 26.06--26.07\,s & 192/192, 7.03--7.06\,s\\
Reth v2.11.0 & error (96/96) & 0/96 (in-flight limit) & 96/96, 4.03--4.05\,s\\
Nethermind 2.2.2 & error (96/96) & 0/96 (delegation gap) & 96/96, 7.02--7.05\,s\\
Erigon v3.8.2$^{b}$ & error (96/96) & 0/96 (any code sender) & 96/96, 3.03--3.04\,s\\
Besu 26.11.2 & error (96/96) & 0/96 (generic nonce err.) & 96/96, 3.05--3.28\,s\\
Besu 25.10.0 & hash (96/96) & 96/96, 1.54--1.57\,s (88 same) & 96/96, 3.08--3.53\,s\\
\bottomrule
\multicolumn{4}{@{}p{0.96\textwidth}@{}}{$^{a}$ In E5, 83/96 intents arrived while tx$_1$ was pending (all erred); 13 arrived after tx$_1$ landed.\newline $^{b}$ One Erigon \texttt{B-direct} seed closed an idle postcheck socket after 202\,s; standalone rerun matched 32/32.}
\end{tabular}
\end{table}

On explicit-error paths, we directly measured \emph{retry-on-error} (submitting at $I_2$ and resubmitting identical bytes once at $R_1$ upon an RPC error, E10). Every rejected payment succeeded on retry (82/82 on Geth \texttt{nolocals}, 96/96 on Reth v1.8.2), with mean waits on the rejected subset of 2.90\,s vs.\ 2.90\,s for same-batch proactive gating on Geth (paired difference $+0.002$\,s $[-0.002, 0.071]$) and 3.28\,s vs.\ 3.40\,s on Reth ($-0.06$\,s $[-0.50, 0.25]$). Proactive gating still avoids wasted RPC errors and brittle client-specific error parsing, while uniquely preventing minute-scale silent deferral on Geth's default path. Finally, folding both payments into one atomic self-call (E8) yields one receipt 1.03\,s after $I_2$ (holding $I_1$ 0.25\,s; 1.28\,s total), giving up separate receipts.

\par\smallskip\noindent\textbf{Finding 3.}~\emph{Live runs across all five major clients confirm silent deferral (Geth default across IPC, HTTP, relay and LB), explicit rejection (Reth, Nethermind, Erigon, Besu 26.11.2, Geth \texttt{nolocals}), and no limit (Besu 25.10.0, 88/96 same-block). Proactive gating succeeds everywhere without 60\,s stalls or RPC errors.}\par\smallskip

\subsection{RQ4: What Can Mainnet Data Show?}\label{sec:rq4}

Table~\ref{tab:mainnet} summarizes the passive data. In the sampled hour, 23 delegated senders had both payments of 34 consecutive pairs included in the same block, so both signed transactions were available to the builder together. Releasing the second payment only after a canonical receipt forgoes this opportunity, though such pairs are mostly contract calls rather than ETH transfers. The public mempool feed jointly recorded none of these 34 pairs and saw the second hash of only one (jointly recording 16\% of delegated pairs vs.\ 54\% of ordinary ones overall, and 0 delegated pairs $\ge$2\,s before the first slot)---consistent with public nodes' single-slot pool limit blocking P2P propagation of a second in-flight transaction. In the Flashbots Protect archive, 17 of 251 senders with a same-block pair were delegated at the parent block (0/17 ETH transfers).

\begin{table}[t]
\centering
\caption{Consecutive-nonce Type-2 pairs on Ethereum mainnet, 22 November 2026. The full-day cohort is the hour sample minus senders with any authorization during the day (207 delegated, 1,775 ordinary).}
\label{tab:mainnet}
\setlength{\tabcolsep}{4pt}
\begin{tabular}{@{}lrr@{}}
\toprule
 & Delegated & Ordinary\\
\midrule
\multicolumn{3}{@{}l}{\emph{One hour, 12:00--13:00 UTC}}\\
Senders / pairs & 209 / 668 & 1,782 / 10,886\\
Both hashes seen by one mempool reporter & 109 & 5,882\\
\quad and both seen $\ge$2\,s before the first slot & 0 & 1,298\\
Same-block pairs (jointly seen in the mempool) & 34 (0) & 2,378 (1,701)\\
\midrule
\multicolumn{3}{@{}l}{\emph{Full day}}\\
Same-block rate, all pairs & 1.31\% & 21.32\%\\
Same-block rate, one pair per sender & 7.25\% & 9.18\%\\
Median inclusion gap, all pairs / one pair per sender & 108\,s / 192\,s & 36\,s / 300\,s\\
\bottomrule
\end{tabular}
\end{table}

The full-day data warn against reading group differences as a policy effect. Over all pairs, delegated senders show a much lower same-block rate and a longer median gap than ordinary ones, but with one pair per sender the gap ordering reverses, because a few high-volume ordinary senders dominate the pair counts. For the 20 senders whose first delegation could be dated within the day and who had pairs on both sides, the median within-sender change in inclusion gap was $+27$\,s (95\% CI $-18$ to 150\,s). None of these sources records wallet intents, failed calls or ingress, so delay rates remain unobserved.

\par\smallskip\noindent\textbf{Finding 4.}~\emph{Mainnet data confirm that delegated same-block pairs occur and that receipt gating would forgo them, but public mempool observations miss such pairs and aggregate inclusion statistics depend on pair weighting. Prevalence requires wallet logs.}\par\smallskip

\section{Discussion}

\subsection{Implications for Wallets}
A wallet should treat a returned hash as acceptance by the node, not by the pool. Whenever an account carries delegation code \emph{or} has an unconfirmed EIP-7702 authorization, and the wallet submits independent payments to standard RPC endpoints rather than an explicit multi-transaction private bundle, it should serialize queued intents (depth-1 FIFO) behind the in-flight receipt and display them as ``waiting for the previous payment''. If the in-flight payment reverts, times out or is replaced, or if fees spike while an intent is held, the wallet needs an explicit product policy (and should sign or refresh gas fees at release time where possible). For ordinary accounts without pending authorizations, holding only adds latency. Although retrying after an error achieves similar latency on explicit-error paths (E10), unpatched wallets surface RPC errors as user-visible failures and error strings vary across clients (Besu's omits delegation), so proactive state-based gating is cleaner. Atomic batching~\cite{eip5792} suits coupled operations sharing one receipt.

\subsection{Implications for Client Developers}
With Besu's November 2026 change, four of the five major clients reject such payments explicitly, leaving Geth's default path as the outlier. Returning a hash for a pool-rejected transaction hides the condition from the caller behind a fixed one-minute timer. Two changes would remove most of this cost: report the temporary rejection to the caller (as an error or distinct status), or wake tracked transactions for a sender when a new head advances its nonce rather than scanning on a 60\,s timer (avoiding full-tracker scans).

\subsection{Threats to Validity}
Our controlled chains run on a single host over loopback IPC/HTTP and P2P without wide-area latency, builder auctions or reorganizations, so absolute waits depend on payload-building intervals and block times. All five major clients are measured live under a shared Prague Engine API harness (E9) alongside dev modes and multi-node HTTP relays (E11), though defaults can evolve across releases (as in Besu 25.10 vs.\ 26.11). Seeds change keys on a fixed arrival schedule rather than production traffic, and our phase-only model can shift by one block near recheck boundaries, so we rely on paired differences. Passive archives span specific days without wallet-side intent logs. \textbf{Ethics.} We sent no public-network transactions, used deterministic test keys, and analyzed public data without de-anonymizing users.

\section{Related Work}

\textbf{Transaction latency.} Pacheco et al.\ measure Ethereum processing times from first mempool sighting to inclusion and relate them to fees~\cite{pacheco2023}, and Liu et al.\ measure waiting times around EIP-1559 with distributed Geth nodes~\cite{liu2022eip1559}. Both start the clock when a transaction becomes visible; we start it at the user's intent and include time held in the wallet. \textbf{Network and mempool measurement.} Prior work characterizes Ethereum peers and topology~\cite{gencer2018,kim2018peers,xia2021ethsniffer}, the effect of geographic distribution with instrumented Geth nodes~\cite{silva2020}, and the conditions under which mempool observations support auditing~\cite{albrecht2026}. Our visibility results add a case in which pool admission limits make public mempool feeds systematically miss a class of pairs. \textbf{Private order flow.} Frontrunning and extractable value motivated private submission channels~\cite{daian2020,qin2022}, whose use and economics have been measured across PoW and PoS~\cite{lyu2025private}; we use one such archive to confirm that delegated same-block pairs flow through private ingress. \textbf{Account abstraction.} ERC-4337 routes user operations through an alternative bundler mempool~\cite{erc4337}, whereas Huang et al.\ study security risks of EIP-7702 smart accounts across seven chains~\cite{huang2026eip7702}; we study the latency consequence of EIP-7702's execution-pool recommendation. \textbf{Blockchain performance evaluation.} Benchmarks and empirical studies compare blockchain platforms~\cite{wang2021xbcbench}, consensus latency~\cite{piao2022raft}, virtual machines~\cite{song2025evm,zhang2024vm} and runtime exceptions with instrumented clients~\cite{liu2019oog}. We follow their controlled methodology while targeting submission semantics.

\section{Conclusion}

EIP-7702's in-flight limit is a one-line recommendation, yet it has produced three client behaviors. Most clients now reject explicitly, but Geth's default path still defers the second payment by up to a minute and conceals this in the RPC response. Holding the second payment until the first receipt removes this delay for delegated wallets and should be avoided for ordinary ones; the choice matters when the two intents are less than one block interval apart. Measuring how often production wallets hit the limit will require wallet-side logs that record intents, ingress, errors and receipts.

\smallskip\noindent\textbf{Data Availability.} Code, traces, logs and audit scripts are available from the corresponding author and will be released upon publication.

\begin{credits}

\subsubsection{\discintname}
The authors have no competing interests to declare that are relevant to the content of this article.
\end{credits}

\begingroup\raggedright
\bibliographystyle{splncs04}
\bibliography{references}

\begin{thebibliography}{10}
\providecommand{\url}[1]{\texttt{#1}}
\providecommand{\urlprefix}{URL }
\providecommand{\doi}[1]{https://doi.org/#1}

\bibitem{albrecht2026}
Albrecht, J., Karame, G.: On the effectiveness of mempool-based transaction
  auditing. In: Proceedings of the ACM Web Conference 2026. pp. 2983--2994. ACM
  (2026). \doi{10.1145/3774904.3792404}

\bibitem{erc4337}
Buterin, V., Weiss, Y., Tirosh, D., Nacson, S., Forshtat, A., Gazso, K., Hess,
  T.: {ERC-4337}: Account abstraction using alt mempool. Ethereum Improvement
  Proposals, \url{https://eips.ethereum.org/EIPS/eip-4337} (2021), last
  accessed 2026/11/29

\bibitem{eip7702}
Buterin, V., Wilson, S., Dietrichs, A., {lightclient}: {EIP-7702}: Set code for
  {EOAs}. Ethereum Improvement Proposals,
  \url{https://eips.ethereum.org/EIPS/eip-7702} (2024), propagation rule:
  \url{https://github.com/ethereum/EIPs/blob/bbc3f95844c3/EIPS/eip-7702.md\#L573-L595},
  accessed 2026/11/26

\bibitem{daian2020}
Daian, P., Goldfeder, S., Kell, T., Li, Y., Zhao, X., Bentov, I., Breidenbach,
  L., Juels, A.: {Flash Boys 2.0}: Frontrunning in decentralized exchanges,
  miner extractable value, and consensus instability. In: IEEE Symposium on
  Security and Privacy (S\&P). pp. 910--927. IEEE (2020).
  \doi{10.1109/SP40000.2020.00040}

\bibitem{eip5792}
{EIP-5792}: Wallet call {API}. Ethereum Improvement Proposals,
  \url{https://eips.ethereum.org/EIPS/eip-5792}, last accessed 2026/11/26

\bibitem{erigonPool}
{Erigon Contributors}: Erigon v3.8.2 (\texttt{8a3f3b2c7a34}): Delegated sender
  limit and raw transaction {RPC}.
  \url{https://github.com/erigontech/erigon/tree/8a3f3b2c7a34}
  (\texttt{txnprovider/txpool/pool.go\#L1143-L1152},
  \texttt{rpc/jsonrpc/send\_transaction.go\#L78-L86}) (2026)

\bibitem{execapis}
{Ethereum Foundation}: Ethereum execution {API} specification: Transaction
  submission.
  \url{https://github.com/ethereum/execution-apis/blob/main/src/eth/submit.yaml},
  last accessed 2026/11/26

\bibitem{xatu}
{ethPandaOps}: Xatu data: Public {Ethereum} network datasets.
  \url{https://github.com/ethpandaops/xatu-data}, last accessed 2026/11/26

\bibitem{l1Packaging}
{EthStaker and DAppNode Contributors}: Default {Geth} flags in {Eth Docker}
  (\texttt{d10477f8f618}) and {DAppNode} (\texttt{7e8e5aa860a8}).
  \url{https://github.com/ethstaker/eth-docker/tree/d10477f8f618}
  (\texttt{geth.yml\#L53-L80}) and
  \url{https://github.com/dappnode/DAppNodePackage-geth/tree/7e8e5aa860a8}
  (\texttt{entrypoint.sh\#L34-L50}) (2026)

\bibitem{flashbotsData}
{Flashbots}: Publishing {Flashbots Protect} and {MEV-Share} data.
  \url{https://collective.flashbots.net/t/publishing-flashbots-protect-and-mev-share-data/3087},
  last accessed 2026/11/26

\bibitem{gencer2018}
Gencer, A.E., Basu, S., Eyal, I., van Renesse, R., Sirer, E.G.:
  Decentralization in {Bitcoin} and {Ethereum} networks. In: Financial
  Cryptography and Data Security (FC 2018). LNCS, vol. 10957, pp. 439--457.
  Springer (2018). \doi{10.1007/978-3-662-58387-6_24}

\bibitem{huang2026eip7702}
Huang, M., Liu, H., Yang, S., Wu, D., Wang, S.: Revealing the dark side of
  smart accounts: An empirical study of {EIP-7702} incurred risks in blockchain
  ecosystem. In: 35th USENIX Security Symposium. pp. 1887--1905. USENIX
  Association (2026)

\bibitem{besuValidator}
{Hyperledger Besu Contributors}: Besu 25.10.0 (\texttt{7c3bc9257959}): Sender
  nonce validation and layered pool.
  \url{https://github.com/besu-eth/besu/tree/7c3bc9257959}
  (\texttt{MainnetTransactionValidator.java\#L308-L339}) (2026)

\bibitem{besuLimits}
{Hyperledger Besu Contributors}: Besu 26.11.2 (\texttt{09b9e94dd585}):
  Delegation limits and {RPC} error mapping.
  \url{https://github.com/besu-eth/besu/tree/09b9e94dd585}
  (\texttt{DelegationLimits.java\#L307-L312},
  \texttt{RpcErrorType.java\#L189-L190}) (2026)

\bibitem{kim2018peers}
Kim, S.K., Ma, Z., Murali, S., Mason, J., Miller, A., Bailey, M.: Measuring
  {Ethereum} network peers. In: Proceedings of the Internet Measurement
  Conference (IMC). pp. 91--104. ACM (2018). \doi{10.1145/3278532.3278542}

\bibitem{liu2019oog}
Liu, C., Gao, J., Li, Y., Chen, Z.: Understanding out of gas exceptions on
  {Ethereum}. In: Blockchain and Trustworthy Systems (BlockSys 2019). CCIS,
  vol.~1156, pp. 505--519. Springer (2019). \doi{10.1007/978-981-15-2777-7_41}

\bibitem{liu2022eip1559}
Liu, Y., Lu, Y., Nayak, K., Zhang, F., Zhang, L., Zhao, Y.: Empirical analysis
  of {EIP-1559}: Transaction fees, waiting times, and consensus security. In:
  Proceedings of the 2022 ACM SIGSAC Conference on Computer and Communications
  Security (CCS). pp. 2099--2113. ACM (2022). \doi{10.1145/3548606.3559341}

\bibitem{lyu2025private}
Lyu, X., Zhang, M., Zhang, X., Niu, J., Zhang, Y., Lin, Z.: Demystifying
  private transactions and their impact in {PoW} and {PoS} {Ethereum}.
  arXiv:2503.23510 (2025)

\bibitem{metamaskPR}
{MetaMask}: Batch transactions for delegated accounts to avoid in-flight tx
  limit. GitHub pull request MetaMask/core \#8125,
  \url{https://github.com/MetaMask/core/pull/8125} (2026)

\bibitem{metamaskIssue}
{MetaMask}: Swaps failing on {Base} and {Polygon} with {JSON-RPC} error
  ``in-flight transaction limit reached for delegated accounts''. GitHub issue
  metamask-mobile \#25595,
  \url{https://github.com/MetaMask/metamask-mobile/issues/25595} (2026)

\bibitem{nethermindFilter}
{Nethermind Contributors}: Nethermind 2.2.2 (\texttt{be201120899e}): Delegated
  account filter and raw transaction {RPC}.
  \url{https://github.com/NethermindEth/nethermind/tree/be201120899e}
  (\texttt{DelegatedAccountFilter.cs\#L14-L40},
  \texttt{EthRpcModule.cs\#L665-L685}) (2026)

\bibitem{opGethBase}
{Optimism and Base Contributors}: op-geth v1.101702.3 (\texttt{7da4560d1fb3})
  sequencer forwarding and {Base} node (\texttt{36cedd918551}).
  \url{https://github.com/ethereum-optimism/op-geth/tree/7da4560d1fb3}
  (\texttt{eth/api\_backend.go\#L332-L357}) and
  \url{https://github.com/base/node/tree/36cedd918551}
  (\texttt{README.md\#L37-L43}) (2026)

\bibitem{pacheco2023}
Pacheco, M., Oliva, G.A., Rajbahadur, G.K., Hassan, A.E.: Is my transaction
  done yet? {An} empirical study of transaction processing times in the
  {Ethereum} blockchain platform. ACM Transactions on Software Engineering and
  Methodology  \textbf{32}(3),  1--46 (2023). \doi{10.1145/3549542}

\bibitem{piao2022raft}
Piao, X., Li, M., Meng, F., Song, H.: Latency analysis for {Raft} consensus on
  {Hyperledger Fabric}. In: Blockchain and Trustworthy Systems (BlockSys 2022).
  CCIS, vol.~1679, pp. 165--176. Springer (2022).
  \doi{10.1007/978-981-19-8043-5_12}

\bibitem{qin2022}
Qin, K., Zhou, L., Gervais, A.: Quantifying blockchain extractable value: How
  dark is the forest? In: IEEE Symposium on Security and Privacy (S\&P). pp.
  198--214. IEEE (2022). \doi{10.1109/SP46214.2022.9833734}

\bibitem{silva2020}
Silva, P., Vav{\v{r}}i{\v{c}}ka, D., Barreto, J., Matos, M.: Impact of
  geo-distribution and mining pools on blockchains: A study of {Ethereum}. In:
  50th Annual IEEE/IFIP International Conference on Dependable Systems and
  Networks (DSN). pp. 245--252. IEEE (2020). \doi{10.1109/DSN48063.2020.00041}

\bibitem{song2025evm}
Song, S., Liao, Z., Chen, T., Luo, X., Zhang, Y., Wang, G.: An empirical study
  on the performance of {EVMs} and {Wasm} {VMs} for smart contract execution.
  In: Blockchain, Metaverse and Trustworthy Systems (BlockSys 2024). CCIS,
  vol.~2264, pp. 215--230. Springer (2025). \doi{10.1007/978-981-96-1411-0_17}

\bibitem{gethDev}
{The go-ethereum Authors}: {Go Ethereum} documentation: Developer mode.
  \url{https://geth.ethereum.org/docs/developers/dapp-developer/dev-mode}, last
  accessed 2026/11/26

\bibitem{gethSource}
{The go-ethereum Authors}: go-ethereum v1.17.10 (\texttt{1df30b18d9ed}) and
  master (\texttt{6fe8b63d41be}, 2026-11-27): Submission path, admission check
  and local tracker.
  \url{https://github.com/ethereum/go-ethereum/tree/1df30b18d9ed}
  (\texttt{eth/api\_backend.go\#L361-L380},
  \texttt{core/txpool/legacypool/legacypool.go\#L593-L626},
  \texttt{core/txpool/locals/errors.go\#L26-L45},
  \texttt{tx\_tracker.go\#L117-L230}) and
  \url{https://github.com/ethereum/go-ethereum/tree/6fe8b63d41be} (2026)

\bibitem{rethSource}
{The Reth Contributors}: Reth v1.8.2 (\texttt{9c30bf7af5e0}) and v2.11.0
  (\texttt{b9abbcc1b982}): Delegated-account pool limits.
  \url{https://github.com/paradigmxyz/reth/tree/9c30bf7af5e0}
  (\texttt{txpool.rs\#L847-L902}, \texttt{config.rs\#L30-L36}) and
  \url{https://github.com/paradigmxyz/reth/tree/b9abbcc1b982}
  (\texttt{config.rs\#L34-L35}, \texttt{txpool.rs\#L939-L990}) (2026)

\bibitem{wang2021xbcbench}
Wang, R., Ye, K., Wang, Y., Xu, C.Z.: {xBCBench}: A benchmarking tool for
  analyzing the performance of blockchain systems. In: Blockchain and
  Trustworthy Systems (BlockSys 2021). CCIS, vol.~1490, pp. 101--114. Springer
  (2021). \doi{10.1007/978-981-16-7993-3_8}

\bibitem{viemReceipt}
{wevm}: viem documentation: \texttt{waitForTransactionReceipt}.
  \url{https://viem.sh/docs/actions/public/waitForTransactionReceipt}, last
  accessed 2026/11/26

\bibitem{xia2021ethsniffer}
Xia, W., Li, Z., Li, Z., Xiong, G., Gou, G.: {EthSniffer}: A global passive
  perspective on {Ethereum}. In: Blockchain and Trustworthy Systems (BlockSys
  2021). CCIS, vol.~1490, pp. 70--84. Springer (2021).
  \doi{10.1007/978-981-16-7993-3_6}

\bibitem{zhang2024vm}
Zhang, Y., Zheng, S., Wang, H., Wu, L., Huang, G., Liu, X.: {VM} matters: A
  comparison of {WASM} {VMs} and {EVMs} in the performance of blockchain smart
  contracts. ACM Transactions on Modeling and Performance Evaluation of
  Computing Systems  \textbf{9}(2),  1--24 (2024). \doi{10.1145/3641103}

\end{thebibliography}
\endgroup

\end{document}